\documentclass[11pt,a4paper]{article}

\usepackage[T1]{fontenc}
\usepackage[margin=2.5cm]{geometry}
\usepackage{amsmath,amssymb}
\usepackage{graphicx}
\usepackage{booktabs}
\usepackage{float}
\usepackage[table]{xcolor}
\usepackage[colorlinks=true,linkcolor=blue,citecolor=red,urlcolor=blue,filecolor=blue,anchorcolor=blue]{hyperref}

\title{A Physics-Informed Grey-Body Factor Model for Kerr Black Holes: Quasinormal Modes, the Low-Frequency Limit and Superradiance}
\author{Muniba Fatima$^{1,*}$,
  Nazek Alessa$^{2}$ and M. Umair Shahzad$^{1,3}$ \\[1ex]
  \small $^{1}$Department of Mathematics, Faculty of Science,\\ 
  \small University of Okara, Okara 56130, Pakistan. \\
  \small $^{2}$Department of Mathematical Sciences, College of Science,\\
\small Princess Nourah bint Abdulrahman University, P.O.Box 84428, Riyadh
11671, Saudi Arabia\\
  \small $^{3}$Department of Technical Sciences, Western Caspian University, Azerbaijan \\[1ex]
  \small $^{*}$Corresponding authors: \texttt{ mushahzad@uo.edu.pk}
}
\date{}

\begin{document}

\maketitle

\begin{abstract}
The grey-body factor of a Kerr black hole decides how much of the Hawking radiation reaches infinity, and it takes negative values for superradiant modes. A physics-informed parametric model of this factor is built for the scalar field and the photon. For frequencies above the superradiant limit $m\Omega_H$, the model joins the low-frequency result of Page with the quasinormal-mode correspondence. The two parts are linked by two constants that follow from the fundamental mode and the first overtone, so no coefficient is fitted to the data in this range. The superradiant range is described by a three-coefficient expression whose coefficients are fitted and tabulated at four spins. The model is compared with a set of Teukolsky solutions that has 132 scalar and 63 photon curves. For $\omega>m\Omega_H$ and $l=1$ to $3$ the median absolute error of $\Gamma$ is $0.0013$ for both fields, and the lobe is reproduced to within $7.2$ per cent of its depth for the photon and $7.1$ per cent for the scalar field. The model gives finite Hawking emission rates. For multipoles up to $l=3$ and spins up to $a_*=0.99$, the power agrees with the Teukolsky value to within $4.6$ per cent for the photon. For the scalar field the difference is $13.8$ per cent at $a_*=0$, where the mode $l=0$ carries most of the power, and $1.4$ per cent or less at $a_*=0.9$ and $0.99$. For the photon, the highest point of the emission spectrum of the model is above the Teukolsky value by $12$ per cent at $a_*=0.9$ and by $17$ per cent at $a_*=0.99$. At $a_*=0.99$ the superradiant range carries about $76$ per cent of the photon power and $74$ per cent of the scalar power, for $l\le3$.
\end{abstract}

\section{Introduction}

A black hole emits particles because of quantum effects near its horizon \cite{hawking1975particle}. The spectrum at infinity is not the thermal spectrum of the horizon. A wave leaving the horizon must cross the potential barrier around the black hole, and part of it is reflected back. The fraction that gets through is the grey-body factor $\Gamma$. It multiplies the thermal spectrum of each mode, and it is needed for the emission rates of both non-rotating and rotating black holes \cite{page1976I,page1976II}.

For a rotating black hole the wave equation separates in the Kerr metric and gives the Teukolsky equation \cite{teukolsky1973,press1973}. Here $\Gamma$ has a feature that does not appear in the non-rotating case. For modes with $\omega<m\Omega_H$, where $m$ is the azimuthal number and $\Omega_H$ is the angular velocity of the horizon, the reflected wave carries more energy than the incident one, and $\Gamma$ is negative. This is superradiant scattering \cite{starobinsky1973}. The same condition appears in the emission rate, whose Bose factor has a pole at $\omega=m\Omega_H$. For the rate to stay finite, $\Gamma$ must go to zero there in proportion to $\omega-m\Omega_H$.

Grey-body factors are found by solving the radial equation numerically. Approximate expressions are useful when the factors are needed for many black holes, as in studies of primordial black holes \cite{calza2025primordialI,calza2025primordialII}. Tabulated grey-body factors of Kerr black holes are available in public codes \cite{arbey2019blackhawk,arbey2021blackhawk2,arbey2026blackhawk3}. One route is the correspondence between grey-body factors and quasinormal modes. It writes $\Gamma$ as a function of the quasinormal frequencies \cite{konoplya2024correspondence}, which are the characteristic frequencies of a black hole \cite{konoplya2011review,berti2009review}. It was extended to rotating black holes \cite{konoplya2025rotating}, and it has been studied for Kerr black holes and compared with other relations of the same kind \cite{huang2025kerr,pedrotti2025trinity}. The choice of method used to compute the grey-body factor has also been examined \cite{arbey2025method,calza2026methodII}, and a review of grey-body factors is available \cite{konoplya2026review}. A second route uses symbolic regression to find analytic expressions from numerical data \cite{yuan2025regrayssion,cranmer2023pysr}. A closed-form grey-body factor with superradiant amplification has also been derived for massless charged scalar fields on the Kerr--Einstein--Maxwell--dilaton--axion black hole \cite{sertkan2026}.

The correspondence is limited to non-superradiant waves \cite{konoplya2025rotating}, and it has been found to break down in the superradiant regime \cite{huang2025kerr,pedrotti2025trinity}. Its values lie between zero and one, so it cannot describe the superradiant range. It also does not go to zero when $\omega\to0$ and stays positive at $\omega=m\Omega_H$. These two properties matter for the emission rate, because the Bose factor is large at low frequency and has a pole at $\omega=m\Omega_H$.

This paper builds a physics-informed model of $\Gamma$ for the scalar field and the photon on Kerr black holes. For $\omega>m\Omega_H$ the model combines the low-frequency result of Page with the quasinormal-mode correspondence. Two constants link them, and these are fixed by the fundamental mode and the first overtone. No coefficient is fitted to the data in this range. For $\omega<m\Omega_H$ the model has a short expression with three fitted coefficients, which are given in a table. Only the modes with $l=m$ are needed, because the other modes have $|\Gamma|$ of at most about $10^{-6}$ in this range. The model is compared with a set of Teukolsky solutions, and the Hawking power and number rates are computed from it.

The main results are as follows. For $\omega>m\Omega_H$ the model has a median absolute error of $0.0013$ in $\Gamma$, which is of the same size as that of the correspondence alone, and it has the correct behaviour at low frequency. The superradiant range is reproduced to within about $7$ per cent of its depth. For $l\le3$ and spins up to $a_*=0.99$, the power agrees with the Teukolsky value to within $4.6$ per cent for the photon. For the scalar field the difference is $1.4$ per cent or less at $a_*=0.9$ and $0.99$ and up to $13.8$ per cent at lower spin, where the mode $l=0$ carries most of the power. At $a_*=0.99$ about three quarters of the power comes from $\omega < m\Omega_H$, so the superradiant range cannot be left out.

The rest of the paper is organised as follows. Section~\ref{sec:gbf} defines the grey-body factor and describes the Teukolsky solver and the data set. Section~\ref{sec:model} builds the model. Section~\ref{sec:results} gives its accuracy and the Hawking emission. Section~\ref{sec:discussion} discusses the limits of the model, and Section~\ref{sec:conclusions} gives the conclusions.

\section{Grey-body factors of Kerr black holes}
\label{sec:gbf}

The grey-body factor of a Kerr black hole is defined through the Teukolsky equation. The first part of this section gives the equation, the boundary conditions and the definition of the grey-body factor, including its negative values in the superradiant range. The second part describes the numerical solver and the tests applied to it. The third part describes the Teukolsky data set, which serves as the reference for the model and for all accuracy statements in the later sections.

\subsection{Teukolsky equation and definition of the grey-body factor}

Units with $G=c=\hbar=1$ are used, and the black hole mass is $M=1$ unless stated otherwise. A Kerr black hole of spin parameter $a$ has horizons at $r_\pm = M \pm \sqrt{M^2-a^2}$, and the dimensionless spin is $a_*=a/M$. The angular velocity and the surface gravity of the outer horizon are
\begin{equation}
\Omega_H = \frac{a}{r_+^2+a^2}, \qquad
\kappa = \frac{r_+-r_-}{2\,(r_+^2+a^2)}.
\end{equation}

A massless field of spin $s$ ($s=0$ for a scalar field and $s=1$ for the photon) with time and azimuthal dependence $e^{-i\omega t + i m \varphi}$ is described by a radial function $R(r)$ for each mode $(l,m)$. This function obeys the Teukolsky equation \cite{teukolsky1973,press1973}
\begin{equation}
\Delta^{-s}\frac{d}{dr}\!\left(\Delta^{s+1}\frac{dR}{dr}\right)
+\left[\frac{K^2-2is(r-M)K}{\Delta}+4is\omega r-\lambda\right]R=0,
\label{eq:teukolsky}
\end{equation}
with $\Delta=r^2-2Mr+a^2$, $K=(r^2+a^2)\omega-am$ and $\lambda=A+a^2\omega^2-2am\omega$. The constant $A$ is the eigenvalue of the spin-weighted spheroidal equation \cite{berti2006spheroidal}, and it reduces to $(l-s)(l+s+1)$ when $a\omega\to0$.

The boundary conditions are set with the tortoise coordinate $dr_*/dr=(r^2+a^2)/\Delta$. At the horizon only an ingoing wave is allowed, $R\propto\Delta^{-s}e^{-ikr_*}$ with $k=\omega-m\Omega_H$. At large radius the solution is a sum of an incoming and an outgoing wave,
\begin{equation}
R \to Y_{\rm in}\,\frac{e^{-i\omega r_*}}{r}+Y_{\rm out}\,\frac{e^{i\omega r_*}}{r^{2s+1}}.
\label{eq:asymptotic}
\end{equation}

The grey-body factor $\Gamma_{slm}(\omega)$ is the fraction of the incident energy flux that crosses the horizon. By energy conservation it equals one minus the energy reflection coefficient. For $\omega>m\Omega_H$ it lies between zero and one. For $\omega<m\Omega_H$ the energy flux at the horizon changes sign, the reflected wave carries more energy than the incident wave, and $\Gamma<0$. This is superradiant scattering \cite{press1973,starobinsky1973}. It occurs only for co-rotating modes with $m>0$, and its size is small compared with the peak value of $\Gamma$ for low spin but grows quickly as $a_*\to1$.

\subsection{Numerical solver and validation}
\label{sec:solver}

The Teukolsky equation, Eq.~(\ref{eq:teukolsky}), is solved for each mode and each frequency. The solution that is purely ingoing at the horizon is started from a Frobenius series about $r=r_+$ with eight terms, evaluated at $r=r_++2\times10^{-3}M$. It is then integrated outward with the eighth-order Runge--Kutta method DOP853 at a relative tolerance of $10^{-12}$. The amplitude $Y_{\rm in}$ in Eq.~(\ref{eq:asymptotic}) is obtained from a linear least-squares fit of the large-radius form of the solution, including the leading terms of its $1/r$ expansion, over the interval $[r_{\max}/2,\,r_{\max}]$. The outer radius is $r_{\max}=\min\{8000,\max[400,\,150/\omega]\}\,M$. Changing this choice shifts $\Gamma$ by about $4\times10^{-6}$. The choice of method matters in the superradiant range: for $a_*=0.999$ the Chandrasekhar formalism gives values about twice as large as those from the direct integration of the Teukolsky equation \cite{arbey2025method}. Here the Teukolsky equation is integrated directly.

The grey-body factor is the ratio of the energy flux through the horizon to the incident energy flux. For $s=0$ the function $u=\sqrt{r^2+a^2}\,R$ obeys a Schr\"odinger-type equation in $r_*$. With $u\to e^{-ikr_*}$ at the horizon and $u\to U_{\rm in}e^{-i\omega r_*}+U_{\rm out}e^{i\omega r_*}$ at large radius, $\Gamma_{0lm}=(k/\omega)/|U_{\rm in}|^2=1-|U_{\rm out}/U_{\rm in}|^2$, and the two forms agree to $1.5\times10^{-10}$ at all data points. For $s=1$ the horizon solution is normalised to $R=\Delta^{-1}e^{-ikr_*}$, and the grey-body factor is $\Gamma_{1lm}=\omega/(2r_+k\,|Y_{\rm in}|^2)$, with $Y_{\rm in}$ from Eq.~(\ref{eq:asymptotic}). This follows from the energy fluxes of Teukolsky and Press \cite{teukolsky1974}, as given in Ref.~\cite{brito2020superradiance}, with $|Y_{\rm hole}|=1$ and $2Mr_+=r_+^2+a^2$.

The photon solver is checked in five ways. For $a_*=0$ the result agrees with the grey-body factor computed from the Regge--Wheeler equation \cite{regge1957} to better than $2\times10^{-5}$. For $\omega\to0$ it reproduces the low-frequency formula of Page \cite{page1976II}, with the spin-dependent prefactor $[(l-s)!\,(l+s)!/((2l)!\,(2l+1)!!)]^2$. For $l=m=1$ at $a_*=0.9$ the ratio of the solver to Eq.~(\ref{eq:page}) is $1.096$, $1.021$ and $1.006$ at $\omega=0.02$, $0.005$ and $0.0015$, and for $a_*=0.99$ it is $1.061$, $1.013$ and $1.004$, so the limit also holds in the superradiant range. The factor $\Gamma$ does not exceed one by more than $3\times10^{-6}$ anywhere in the data set. The sign of $\Gamma$ agrees with the sign of $\omega-m\Omega_H$ at every data point. Finally, for $l=m=1$ at $a_*=0.99$ the largest negative value of $\Gamma$ is $-4.07\times10^{-2}$, which is consistent with the maximum amplification of about $4$ per cent given for massless photons in Ref.~\cite{calza2026proca}. For the scalar field the largest value of $\Gamma$ in the data set is $1+1.4\times10^{-10}$.

\subsection{Teukolsky data set}

The scalar data set contains the modes $l=0,\dots,3$ at nine spins, $a_*=0$, $0.15$, $0.3$, $0.45$, $0.6$, $0.75$, $0.9$, $0.95$ and $0.99$. This gives 132 curves of $\Gamma$ against $\omega$ up to $\omega M=2.4$. The photon data set contains the modes $l=1,2,3$ at the five spins $a_*=0$, $0.3$, $0.6$, $0.9$ and $0.99$. It has 63 curves and 3644 points, in the range $\omega M\approx0.01$ to $2.4$. For $a_*=0$ only $m=0$ is computed, because $\Gamma$ does not depend on $m$. For $a_*>0$ all values $-l\le m\le l$ are included, which gives 15 curves per spin and per field for $l=1,2,3$.

The superradiant amplification is largest for the mode $l=m=1$. Table~\ref{tab:amp} gives the largest value of $|\Gamma|$ in the superradiant range for the photon.

\begin{table}[!htbp]
\centering
\caption{Largest superradiant amplification $|\Gamma|_{\max}$ of the photon mode $l=m=1$ for several spins.}
\label{tab:amp}
\begin{tabular}{cc}
\toprule
$a_*$ & $|\Gamma|_{\max}$ (per cent) \\
\midrule
0.30 & 0.004 \\
0.60 & 0.103 \\
0.90 & 1.426 \\
0.99 & 4.068 \\
\bottomrule
\end{tabular}
\end{table}

\section{The physics-informed model}
\label{sec:model}

The model has three parts. The first part is the low-frequency expression of Page, which gives the correct behaviour of the grey-body factor when the frequency is small. The second part uses the fundamental quasinormal mode and the first overtone to describe the rise of the grey-body factor towards one. The two parts are joined with two numbers that are fixed by the quasinormal modes, so no coefficient is fitted to the Teukolsky data for $\omega>m\Omega_H$. The third part describes the superradiant range $\omega<m\Omega_H$ with a short expression that has fitted coefficients.

\subsection{Low-frequency limit}

For $M\omega\ll1$ the grey-body factor of a Kerr black hole follows from matching the solutions near the horizon and far from it \cite{page1976II,starobinsky1974}. The result is
\begin{equation}
\Gamma_{\rm P}(\omega)=\left[\frac{(l-s)!\,(l+s)!}{(2l)!\,(2l+1)!!}\right]^{2}
\,\frac{2k}{\kappa}\left(\frac{A_H\kappa\,\omega}{2\pi}\right)^{2l+1}
\prod_{n=1}^{l}\left[1+\left(\frac{k}{n\kappa}\right)^{2}\right],
\label{eq:page}
\end{equation}
where $k=\omega-m\Omega_H$ and $A_H=4\pi(r_+^2+a^2)$ is the horizon area. This expression goes to zero as $\omega^{2l+1}$ when $\omega\to0$ for $m\ne0$ and as $\omega^{2l+2}$ for $m=0$, because $k=\omega$ in that case. Close to $\omega=m\Omega_H$ it is proportional to $k$. It changes sign at $\omega=m\Omega_H$ and is negative in the superradiant range. The numerical solver reproduces this limit for the photon (Section~\ref{sec:solver}).

\subsection{Quasinormal-mode input for the non-superradiant range}

The grey-body factor can be written as $\Gamma=1/(1+e^{2\pi i\mathcal{K}})$, where $\mathcal{K}$ is obtained from the Wentzel--Kramers--Brillouin (WKB) expansion around the peak of the effective potential \cite{konoplya2024correspondence,iyer1987}. For rotating black holes, $\mathcal{K}$ is expressed through the fundamental mode $\omega_0$ and the first overtone $\omega_1$ of the same $(s,l,m)$ \cite{konoplya2025rotating}. With $\omega_n=R_n+iI_n$ and $I_n<0$, the second-order formula is
\begin{align}
i\mathcal{K}={}&\frac{x}{4R_0I_0}\left[1+\frac{(R_0-R_1)^2}{32I_0^2}-\frac{3I_0-I_1}{24I_0}\right]-\frac{R_0-R_1}{16I_0}\nonumber\\
&-\frac{x^2}{16R_0^3I_0}\left[1+\frac{R_0(R_0-R_1)}{4I_0^2}\right]\nonumber\\
&+\frac{x^3}{32R_0^5I_0}\left[1+\frac{R_0(R_0-R_1)}{4I_0^2}+R_0^2\left(\frac{(R_0-R_1)^2}{16I_0^4}-\frac{3I_0-I_1}{12I_0}\right)\right],
\label{eq:K}
\end{align}
with $x=\omega^2-R_0^2$. This relation is derived for non-superradiant waves. It gives values between zero and one, so it cannot describe $\Gamma<0$.

The quasinormal frequencies are computed with the continued-fraction method of Leaver \cite{leaver1985}. The angular separation constant is obtained from the spin-weighted spheroidal equation \cite{berti2006spheroidal}. Each mode is started at $a_*=0$ and followed to higher spin, in steps of $0.03$ up to $a_*=0.9$ and in steps of $0.0025$ from $a_*=0.9$ to $a_*=0.99$. The fundamental mode and the first overtone are followed separately. Repeating the tracking with a step of $0.005$ above $a_*=0.9$ gives frequencies that agree to within $10^{-4}$ for all $1116$ values with $a_*>0.9$. For the modes with $l\le3$ the fundamental modes and first overtones agree with those of the public package \texttt{qnm} \cite{stein2019qnm} to within $4\times10^{-5}$, for $160$ values at $a_*=0.3$, $0.6$, $0.9$ and $0.99$, and $152$ of them agree to within $10^{-8}$.

Two properties of Eq.~(\ref{eq:K}) matter for the emission rate. First, $\Gamma$ from this formula does not go to zero when $\omega\to0$, whereas the true grey-body factor goes to zero as $\omega^{2l+1}$ for $m\ne0$ and as $\omega^{2l+2}$ for $m=0$. Second, it stays positive at $\omega=m\Omega_H$, where the Bose factor $1/(e^{2\pi k/\kappa}-1)$ diverges as $\kappa/(2\pi k)$. The true grey-body factor vanishes there in proportion to $k$, which keeps the emission rate finite.

\subsection{Matching of the two regimes}
\label{sec:matching}

Let $\omega_h$ be the frequency at which $i\mathcal{K}=0$, so that the formula gives $\Gamma=1/2$. A numerical search finds a root of $i\mathcal{K}$ between $\max(0.5R_0,\,m\Omega_H)$ and $1.6R_0$ for every mode in the data set. A scan of $4000$ points in this interval finds exactly one sign change of $i\mathcal{K}$ for each of the $131$ curves of the accuracy test in Section~\ref{sec:results}, so the root is unique. For $\omega>m\Omega_H$ the model is
\begin{equation}
\Gamma(\omega)=\sigma\!\left[\ln\Gamma_{\rm P}(\omega)+c_1\omega+c_2\omega^2\right],
\qquad \sigma(y)=\frac{1}{1+e^{-y}}.
\label{eq:model}
\end{equation}
At low frequency $\ln\Gamma_{\rm P}$ is large and negative, so $\Gamma\simeq\Gamma_{\rm P}$. At high frequency the polynomial term dominates and $\Gamma\to1$.

The two constants $c_1$ and $c_2$ are fixed by two conditions at $\omega_h$. The argument of $\sigma$ vanishes there, and its slope equals the slope of $-2\pi\,i\mathcal{K}$:
\begin{align}
\ln\Gamma_{\rm P}(\omega_h)+c_1\omega_h+c_2\omega_h^2&=0,\nonumber\\
\frac{\Gamma_{\rm P}'(\omega_h)}{\Gamma_{\rm P}(\omega_h)}+c_1+2c_2\omega_h&=-2\pi\,\frac{d(i\mathcal{K})}{d\omega}\bigg|_{\omega_h}.
\label{eq:conditions}
\end{align}
These are two linear equations for $c_1$ and $c_2$, and their solution is given in Appendix~\ref{app:deriv}. All quantities in them come from the horizon parameters and from $\omega_0$ and $\omega_1$. No Teukolsky data enter, so this part of the model has no fitted parameters.

For the scalar mode $l=0$ at $a_*=0$ and $0.3$ the constant $c_2$ is negative, and Eq.~(\ref{eq:model}) then falls to zero at high frequency. For these two curves the model above $\omega_h$ is replaced by $\Gamma=1/(1+e^{2\pi i\mathcal{K}})$. This expression equals $1/2$ at $\omega_h$ and has the same slope there, so it joins Eq.~(\ref{eq:model}) smoothly. No other mode has a negative $c_2$.

\subsection{Fitted superradiant lobe}

For $m>0$ and $\omega<m\Omega_H$ the grey-body factor is written as
\begin{equation}
\Gamma(\omega)=\Gamma_{\rm P}(\omega)\,\exp\!\left(b_2\xi^2+b_4\xi^4+b_6\xi^6\right),
\qquad \xi=\frac{\omega}{m\Omega_H}.
\label{eq:lobe}
\end{equation}
Here $\Gamma_{\rm P}$ is negative and carries the dependence on $k$ and on $\omega^{2l+1}$. The exponential factor is fitted to the Teukolsky data. It equals one at $\omega=0$ and grows with $\omega$, and its value at $\omega=m\Omega_H$ is $F_L=\exp(b_2+b_4+b_6)$, which ranges from $1.8$ for the scalar mode $l=m=1$ at $a_*=0.3$ to $3\times10^{7}$ for the photon mode $l=m=3$ at $a_*=0.99$. The Page expression fixes the zero at $\omega=m\Omega_H$ and the $\omega^{2l+1}$ dependence, and the exponential corrects its size by these factors. Eq.~(\ref{eq:page}) alone is a low-frequency expression of the kind given for the amplification factor in Ref.~\cite{brito2020superradiance}, and the exponential factor shows how far it is from the data near the superradiant limit. The coefficients $b_2$, $b_4$ and $b_6$ are found by a linear least-squares fit of $\ln(\Gamma/\Gamma_{\rm P})$ to $\xi^2$, $\xi^4$ and $\xi^6$ over the Teukolsky points with $\omega<m\Omega_H$. A separate fit is made for each field, each mode with $l=m$, and each spin.

Only the modes with $l=m$ are fitted. For $l\ne m$ the largest negative value of $\Gamma$ in the data set is about $10^{-6}$ at $a_*=0.6$, $0.9$ and $0.99$, which is at least four orders of magnitude below the value for $l=m=1$. These modes are set to zero in the superradiant range.

The coefficients are listed in Table~\ref{tab:lobe}. They change smoothly with $l$ and $a_*$, but no closed expression in $l$ and $a_*$ is available for them. With these coefficients the lobe is reproduced to within $7.2$ per cent of its depth for the photon and $7.1$ per cent for the scalar field, with median errors of $3.8$ and $2.7$ per cent.

\begin{table}[!htbp]
\centering
\caption{Coefficients of the superradiant lobe, Eq.~(\ref{eq:lobe}), for the modes with $l=m$. The depth is the largest $|\Gamma|$ in the lobe. $F_L=\exp(b_2+b_4+b_6)$ is the value of the exponential factor at $\omega=m\Omega_H$. The error is the largest difference between the fit and the Teukolsky data in the lobe, divided by the depth. Modes that are not listed have a depth below $10^{-6}$ or fewer than eight data points in the lobe, and are set to zero.}
\label{tab:lobe}
\begin{tabular}{lcccccccc}
\toprule
Field & $l=m$ & $a_*$ & Depth & $b_2$ & $b_4$ & $b_6$ & $F_L$ & Error (\%) \\
\midrule
Photon & 1 & 0.30 & $3.63\times10^{-5}$ & 1.760 & -2.795 & 1.780 & 2.11 & 2.0 \\
Photon & 1 & 0.60 & $1.03\times10^{-3}$ & 3.480 & -3.991 & 2.083 & 4.82 & 2.9 \\
Photon & 2 & 0.60 & $2.52\times10^{-5}$ & 6.234 & -7.014 & 3.703 & 18.6 & 6.7 \\
Photon & 1 & 0.90 & $1.43\times10^{-2}$ & 6.091 & -5.352 & 2.861 & 36.6 & 3.9 \\
Photon & 2 & 0.90 & $1.72\times10^{-3}$ & 9.736 & -7.344 & 4.157 & 699 & 4.2 \\
Photon & 3 & 0.90 & $2.44\times10^{-4}$ & 13.601 & -9.921 & 5.802 & $1.31\times10^{4}$ & 7.2 \\
Photon & 1 & 0.99 & $4.07\times10^{-2}$ & 6.865 & -4.759 & 4.485 & 729 & 3.5 \\
Photon & 2 & 0.99 & $9.35\times10^{-3}$ & 10.964 & -8.212 & 9.187 & $1.53\times10^{5}$ & 3.8 \\
Photon & 3 & 0.99 & $2.82\times10^{-3}$ & 15.196 & -11.739 & 13.750 & $2.97\times10^{7}$ & 2.0 \\
\midrule
Scalar & 1 & 0.30 & $8.73\times10^{-6}$ & 1.471 & -1.926 & 1.038 & 1.79 & 1.6 \\
Scalar & 1 & 0.60 & $2.23\times10^{-4}$ & 2.991 & -3.465 & 1.853 & 3.97 & 2.7 \\
Scalar & 2 & 0.60 & $1.04\times10^{-5}$ & 5.809 & -6.385 & 3.365 & 16.3 & 5.6 \\
Scalar & 1 & 0.90 & $2.13\times10^{-3}$ & 4.605 & -3.697 & 2.069 & 19.6 & 3.4 \\
Scalar & 2 & 0.90 & $4.95\times10^{-4}$ & 8.750 & -6.561 & 3.881 & 433 & 5.9 \\
Scalar & 3 & 0.90 & $9.54\times10^{-5}$ & 12.910 & -9.682 & 5.939 & $9.58\times10^{3}$ & 7.1 \\
Scalar & 1 & 0.99 & $3.66\times10^{-3}$ & 4.513 & -2.301 & 3.157 & 215 & 2.1 \\
Scalar & 2 & 0.99 & $1.84\times10^{-3}$ & 9.141 & -6.121 & 7.992 & $6.06\times10^{4}$ & 1.8 \\
Scalar & 3 & 0.99 & $7.90\times10^{-4}$ & 13.770 & -10.180 & 12.891 & $1.44\times10^{7}$ & 1.3 \\
\bottomrule
\end{tabular}
\end{table}

\section{Results}
\label{sec:results}

This section compares the model with the Teukolsky data. The first part gives the accuracy of the grey-body factor for $\omega>m\Omega_H$. The second part gives the accuracy of the superradiant lobe. The third part gives the Hawking power and number rates that follow from the model.

\subsection{Accuracy of the grey-body factor}

The accuracy of the model for $\omega>m\Omega_H$ is measured against the Teukolsky data at the five spins $a_*=0,\,0.3,\,0.6,\,0.9$ and $0.99$, for $l=1,2,3$ and all $m$. This gives 63 curves for each field. For each curve, the largest absolute difference between the model and the Teukolsky value of $\Gamma$ is taken over all points with $\omega>m\Omega_H$. Table~\ref{tab:err} gives the median and the largest of these values over the curves. The quasinormal-mode formula, $\Gamma=1/(1+e^{2\pi i\mathcal{K}})$ with $i\mathcal{K}$ from Eq.~(\ref{eq:K}), is listed next to the model.

\begin{table}[!htbp]
\centering
\caption{Absolute error of $\Gamma$ for $\omega>m\Omega_H$: median and largest value of the maximum error per curve. QNM denotes the quasinormal-mode formula.}
\label{tab:err}
\begin{tabular}{lcc cc cc}
\toprule
 & & & \multicolumn{2}{c}{QNM formula} & \multicolumn{2}{c}{Model}\\
\cmidrule(lr){4-5}\cmidrule(lr){6-7}
Field & $l$ & Curves & Median & Largest & Median & Largest\\
\midrule
Photon & 1 & 13 & 0.0129 & 0.0457 & 0.0088 & 0.0299\\
Photon & 2 & 21 & 0.0018 & 0.0117 & 0.0015 & 0.0072\\
Photon & 3 & 29 & 0.0006 & 0.0035 & 0.0008 & 0.0045\\
Photon & 1--3 & 63 & 0.0011 & 0.0457 & 0.0013 & 0.0299\\
\midrule
Scalar & 0 & 5 & 0.0694 & 0.0818 & 0.0549 & 0.0770\\
Scalar & 1 & 13 & 0.0066 & 0.0289 & 0.0056 & 0.0289\\
Scalar & 2 & 21 & 0.0015 & 0.0034 & 0.0014 & 0.0036\\
Scalar & 3 & 29 & 0.0005 & 0.0011 & 0.0008 & 0.0045\\
Scalar & 1--3 & 63 & 0.0010 & 0.0289 & 0.0013 & 0.0289\\
\bottomrule
\end{tabular}
\end{table}

The errors of the model and of the formula are of the same size. For $l=1$ the model is somewhat closer to the data, with a median of $0.0088$ against $0.0129$ for the photon and $0.0056$ against $0.0066$ for the scalar field. For $l=3$ the formula is closer, with a median of $0.0006$ against $0.0008$ for the photon and $0.0005$ against $0.0008$ for the scalar field, and a largest error of $0.0035$ against $0.0045$ for the photon and $0.0011$ against $0.0045$ for the scalar field. Over all curves the median error is $0.0013$ for the model and $0.0011$ (photon) and $0.0010$ (scalar) for the formula. The largest error of the model is $0.030$ for the photon and $0.029$ for the scalar field, in both cases for $l=m=1$ at $a_*=0.99$. For the scalar field the formula has the same largest error, $0.029$, for the same curve.

The scalar mode $l=0$ is listed separately in Table~\ref{tab:err}, for the five spins. The largest error of the model for this mode is $0.077$ at $a_*=0$ and $0.074$ at $a_*=0.3$, both at $\omega\approx0.19$, and it is $0.055$, $0.015$ and $0.050$ at $a_*=0.6$, $0.9$ and $0.99$. For $\omega>0.7$ the error is below $10^{-4}$ at all five spins. The constant $c_2$ is negative at $a_*=0$ and $0.3$, and the rule given in Section~\ref{sec:matching} is used for these two curves.

The model was also tested at the four further spins of the scalar data set, $a_*=0.15$, $0.45$, $0.75$ and $0.95$, which are not part of Table~\ref{tab:err}. No coefficient of the model for $\omega>m\Omega_H$ depends on these data. For $l=1$ to $3$ and all $m$ this gives $60$ curves, with a median error of $0.0013$ and a largest error of $0.0080$. For $l=0$ the median is $0.058$ and the largest error is $0.076$, at the same size as in Table~\ref{tab:err}.

\begin{figure}[!htbp]
\centering
\includegraphics[width=\textwidth]{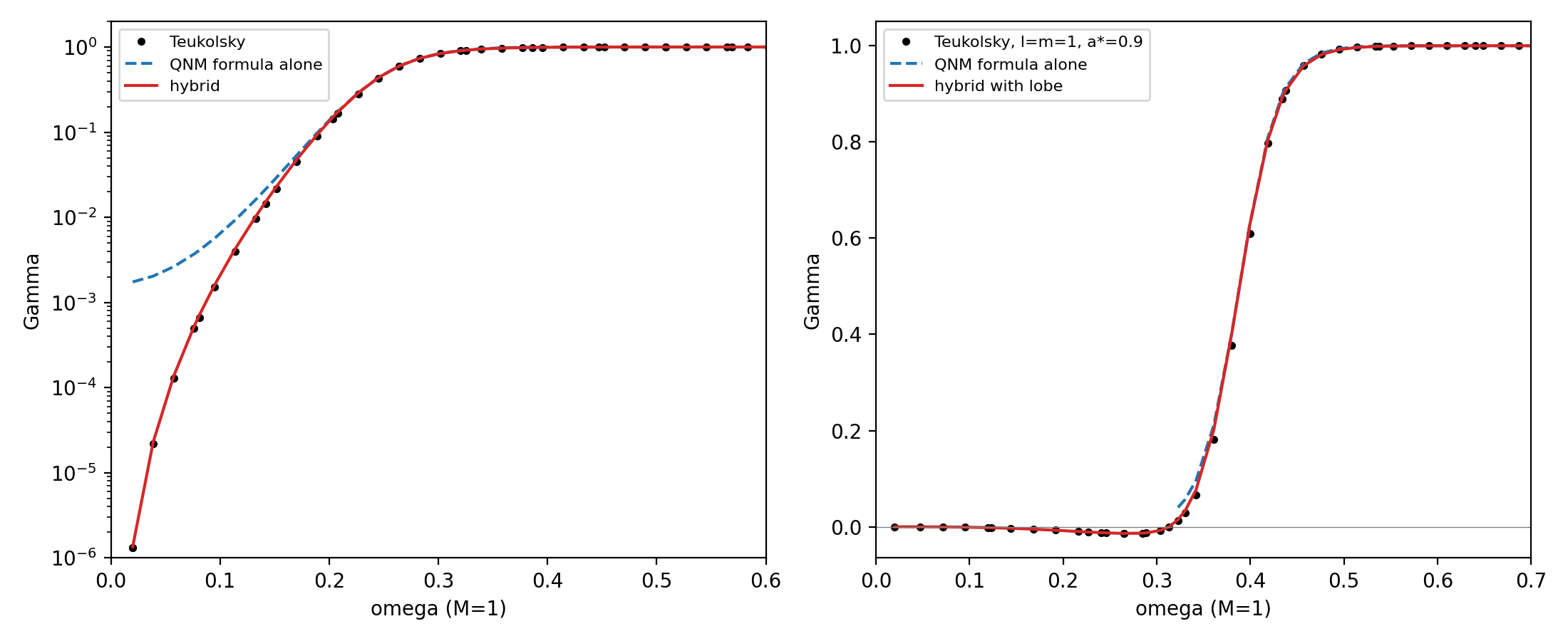}
\caption{Grey-body factor of the photon. Left: $l=1$, $m=0$ and $a_*=0$, on a logarithmic scale. Right: $l=m=1$ and $a_*=0.9$, including the superradiant range. The dots are the Teukolsky data, the dashed line is the quasinormal-mode formula alone, and the solid line is the model.}
\label{fig:hybrid}
\end{figure}

The two descriptions differ at low frequency. The left panel of Fig.~\ref{fig:hybrid} shows the photon with $l=1$, $m=0$ and $a_*=0$ on a logarithmic scale. At $\omega=0.02$ the Teukolsky value is $1.3\times10^{-6}$, the model gives $1.4\times10^{-6}$, and the formula gives $1.7\times10^{-3}$. The formula levels off at a finite value as $\omega\to0$, and the model follows the data down to the lowest frequency in the data set.

\subsection{Accuracy of the superradiant lobe}

The lobe fit is tested on the Teukolsky points with $\omega<m\Omega_H$ for the modes listed in Table~\ref{tab:lobe}. There are nine such modes for each field. The error of each mode is the largest difference between the fit and the data, divided by the depth of the lobe. For the photon the largest error is $7.2$ per cent of the depth and the median is $3.8$ per cent. For the scalar field they are $7.1$ and $2.7$ per cent. Setting $\Gamma=0$ in the lobe would give an error of $100$ per cent of the depth.

The largest relative errors occur for $l=3$ at $a_*=0.9$ ($7.2$ per cent for the photon and $7.1$ per cent for the scalar field) and for $l=2$ at $a_*=0.6$ for the photon ($6.7$ per cent) and at $a_*=0.9$ for the scalar field ($5.9$ per cent). These are modes with a small depth. The largest absolute error of the fit is $1.4\times10^{-3}$, for the photon with $l=m=1$ at $a_*=0.99$, where the depth is $4.1\times10^{-2}$. For the scalar field the largest absolute error is $7.6\times10^{-5}$.

\begin{figure}[!htbp]
\centering
\includegraphics[width=\textwidth]{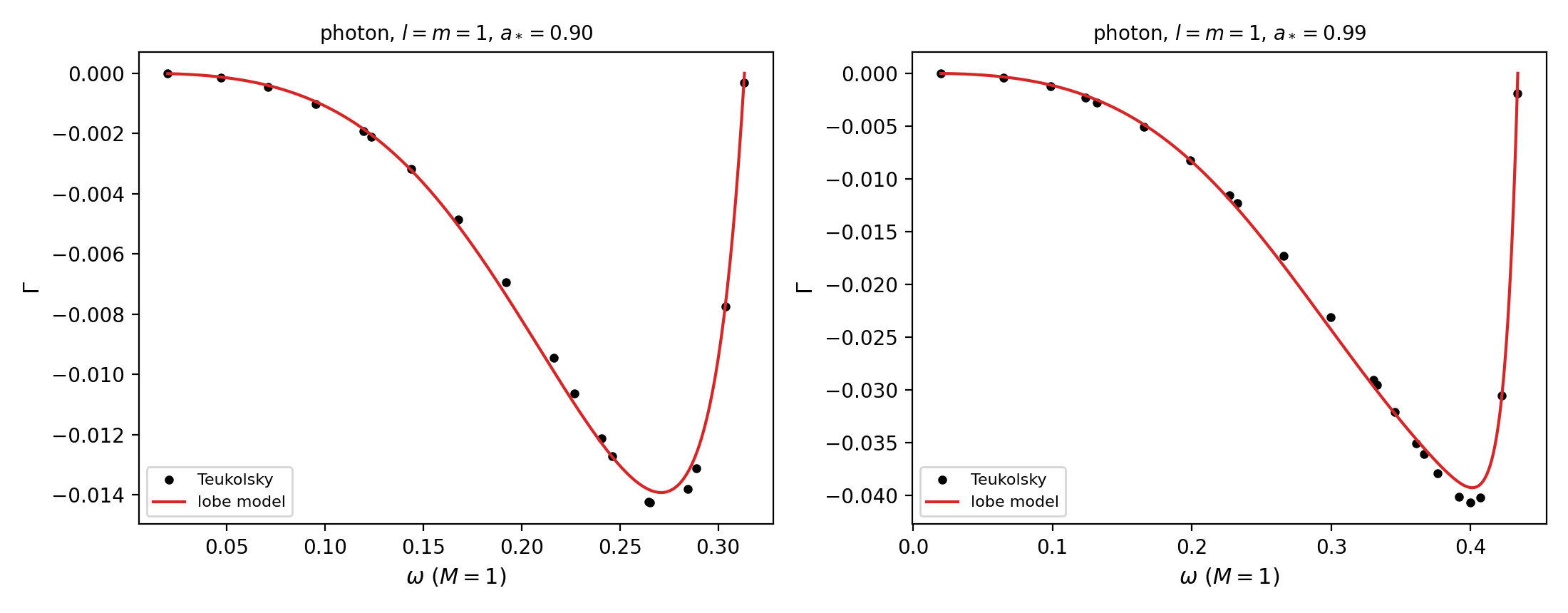}
\caption{Superradiant range of the photon grey-body factor for $l=m=1$. Left: $a_*=0.9$. Right: $a_*=0.99$. The dots are the Teukolsky data and the line is the lobe model, Eq.~(\ref{eq:lobe}).}
\label{fig:lobe}
\end{figure}

The lobe of the photon with $l=m=1$ is shown in Fig.~\ref{fig:lobe} for $a_*=0.9$ and $a_*=0.99$. It has a depth of $1.4\times10^{-2}$ at $a_*=0.9$ and $4.1\times10^{-2}$ at $a_*=0.99$, and the fit follows the Teukolsky points to within $3.9$ and $3.5$ per cent of these depths. The largest differences are close to the minimum of the lobe. The model passes through zero at $\omega=m\Omega_H$ and joins the rise of $\Gamma$ without a visible break, as the right panel of Fig.~\ref{fig:hybrid} shows for $a_*=0.9$.

\subsection{Hawking emission: power and number rates}

The Hawking emission of a Kerr black hole follows from the grey-body factors. For a field of spin $s$, the number of quanta emitted per unit time and frequency is
\begin{equation}
\frac{d^2N}{dt\,d\omega}=\frac{g_s}{2\pi}\sum_{l,m}\frac{\Gamma_{slm}(\omega)}{e^{2\pi k/\kappa}-1},
\qquad g_0=1,\quad g_1=2,
\label{eq:rates}
\end{equation}
where $g_s$ counts the polarisations and $k=\omega-m\Omega_H$. The number rate $N$ is the integral of Eq.~(\ref{eq:rates}) over $\omega$, and the power $P$ is the integral of $\omega\,d^2N/dt\,d\omega$. Both are computed with $M=1$ for $0.02\le\omega\le2.4$, with a sum over all $m$ and over $l\le3$. At $a_*=0$ the sum over $m$ is replaced by the factor $2l+1$ for each $l$. The scalar sum includes the mode $l=0$, and the photon has no mode with $l=0$. The same range and the same sum are used for the model and for the Teukolsky data, so the ratios in this subsection compare the same quantity. The Teukolsky grey-body factor is interpolated with a monotone piecewise cubic function on a uniform grid of step $10^{-4}$. Within $|k|<0.003$ of $m\Omega_H$ it is replaced by a function that is linear in $k$ on each side, vanishes at $\omega=m\Omega_H$ and equals the data at $k=\pm0.003$, so that its product with the Bose factor stays finite. Interpolating $\Gamma/k$ instead, which is smooth through the threshold, changes the Teukolsky power and number totals by at most $0.8$ per cent for the photon and $1.4$ per cent for the scalar field at $a_*=0.6$, $0.9$ and $0.99$.

Two properties of Eq.~(\ref{eq:rates}) matter for the model. At $\omega=m\Omega_H$ the Bose factor diverges, so $\Gamma$ must vanish there in proportion to $k$ for the rate to stay finite. This is the case for the model, because $\Gamma_{\rm P}\propto k$ (Appendix~\ref{app:deriv}). For $\omega<m\Omega_H$ both $\Gamma$ and the Bose factor are negative, so the lobe adds a positive contribution to the emission.

The power and the number rate of the model are given in Tables~\ref{tab:power} and~\ref{tab:number} as ratios to the values from the Teukolsky grey-body factors. The column ``Full'' is the complete model, including the lobe. The column ``No lobe'' sets $\Gamma=0$ for $\omega<m\Omega_H$. The column ``Zeroed'' uses the Teukolsky data with the negative values of $\Gamma$ set to zero, which shows how much of the emission comes from the superradiant range.

\begin{table}[!htbp]
\centering
\caption{Hawking power of the model divided by the power from the Teukolsky grey-body factors, for $l\le3$. The scalar sum includes $l=0$.}
\label{tab:power}
\begin{tabular}{c ccc ccc}
\toprule
 & \multicolumn{3}{c}{Photon} & \multicolumn{3}{c}{Scalar}\\
\cmidrule(lr){2-4}\cmidrule(lr){5-7}
$a_*$ & Full & No lobe & Zeroed & Full & No lobe & Zeroed\\
\midrule
0    & 1.020 & 1.020 & 1.000 & 1.138 & 1.138 & 1.000\\
0.3  & 1.021 & 1.020 & 0.999 & 1.126 & 1.126 & 1.000\\
0.6  & 1.033 & 0.994 & 0.962 & 1.076 & 1.066 & 0.990\\
0.9  & 1.046 & 0.719 & 0.674 & 1.014 & 0.771 & 0.756\\
0.99 & 1.011 & 0.250 & 0.239 & 1.010 & 0.262 & 0.259\\
\bottomrule
\end{tabular}
\end{table}

\begin{table}[!htbp]
\centering
\caption{Number rate of the model divided by the number rate from the Teukolsky grey-body factors, for $l\le3$. The scalar sum includes $l=0$.}
\label{tab:number}
\begin{tabular}{c ccc ccc}
\toprule
 & \multicolumn{3}{c}{Photon} & \multicolumn{3}{c}{Scalar}\\
\cmidrule(lr){2-4}\cmidrule(lr){5-7}
$a_*$ & Full & No lobe & Zeroed & Full & No lobe & Zeroed\\
\midrule
0    & 1.024 & 1.024 & 1.000 & 1.183 & 1.183 & 1.000\\
0.3  & 1.025 & 1.019 & 0.994 & 1.172 & 1.172 & 1.000\\
0.6  & 1.037 & 0.957 & 0.920 & 1.127 & 1.117 & 0.990\\
0.9  & 1.051 & 0.627 & 0.578 & 1.030 & 0.794 & 0.763\\
0.99 & 1.017 & 0.202 & 0.189 & 1.020 & 0.219 & 0.207\\
\bottomrule
\end{tabular}
\end{table}

\begin{figure}[!htbp]
\centering
\includegraphics[width=\textwidth]{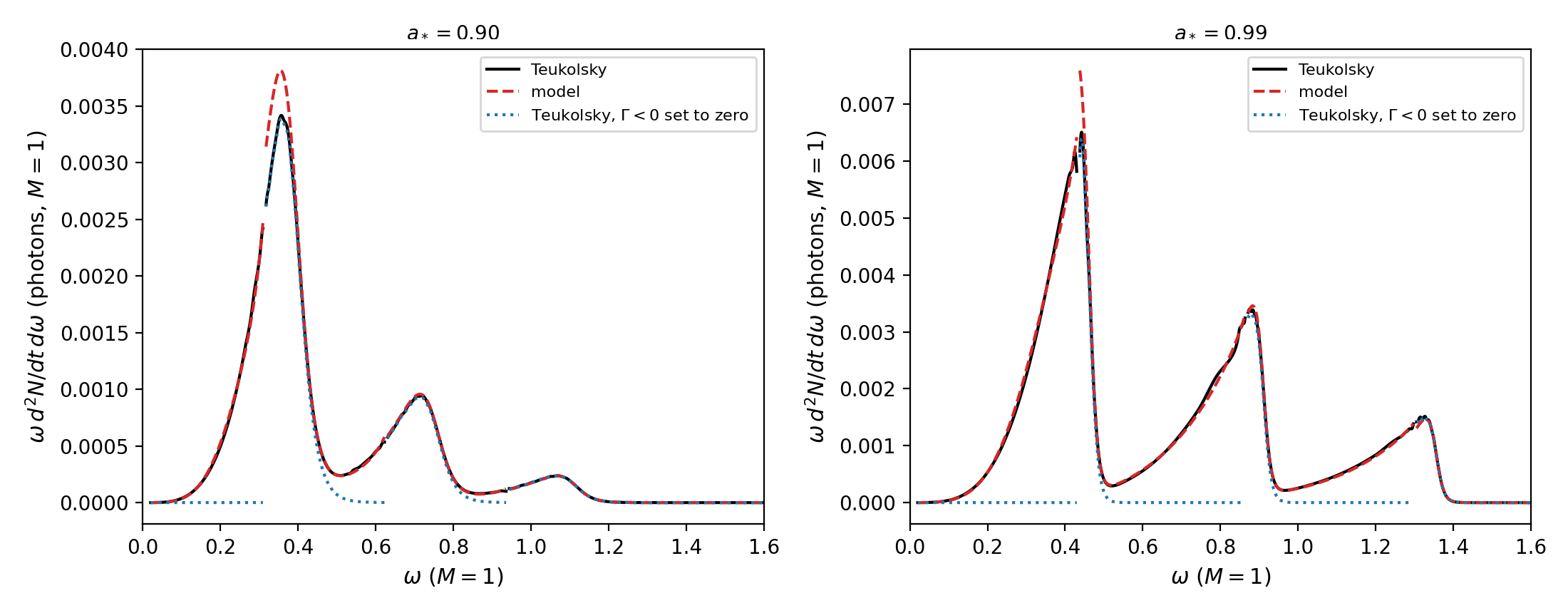}
\caption{Hawking emission spectrum of the photon, summed over $l\le3$ and all $m$, for $a_*=0.9$ (left) and $a_*=0.99$ (right). The solid line is the Teukolsky result, the dashed line is the model, and the dotted line is the Teukolsky result with $\Gamma<0$ set to zero.}
\label{fig:spectrum}
\end{figure}

The emission spectrum of the photon is shown in Fig.~\ref{fig:spectrum} for $a_*=0.9$ and $a_*=0.99$, summed over $l\le3$ and all $m$. Narrow windows of width $0.008$ around $\omega=m\Omega_H$ are left out of the curves. In these windows the interpolated Teukolsky $\Gamma$ does not vanish exactly at $\omega=m\Omega_H$, and the Bose factor diverges there. The model follows the Teukolsky spectrum over the whole range, apart from a step at $\omega=m\Omega_H$ that lies inside the omitted windows (Appendix~\ref{app:deriv}). At $a_*=0.99$ the omitted windows contain $4.4$ per cent of the Teukolsky power for the photon and $3.2$ per cent for the scalar field, and the model gives $4.9$ and $3.3$ per cent of the Teukolsky total in the same windows. At the maximum of the curve it is above the Teukolsky value by $12$ per cent at $a_*=0.9$ and by $17$ per cent at $a_*=0.99$. The dotted curve shows that the part of the spectrum below the peak comes from $\omega<m\Omega_H$ at both spins.

The full model reproduces the Teukolsky power to within $4.6$ per cent for the photon at all five spins. For the scalar field the difference is $13.8$, $12.6$, $7.6$, $1.4$ and $1.0$ per cent at $a_*=0$, $0.3$, $0.6$, $0.9$ and $0.99$. For the photon at $a_*=0$ it is $2.0$ per cent above the Teukolsky power, so this level of difference is present before superradiance plays any role. At this spin the photon mode $l=1$ carries $98.0$ per cent of the power and its ratio is $1.020$, and the ratios for $l=2$ and $3$ are $1.007$ and $1.004$. For the scalar field the ratios are $1.020$, $1.012$ and $1.010$ for $l=1$, $2$ and $3$. The scalar mode $l=0$ carries $90.0$, $84.4$, $60.7$, $8.7$ and $0.1$ per cent of the scalar Teukolsky power at $a_*=0$, $0.3$, $0.6$, $0.9$ and $0.99$. For this mode the model is above the data by $8$ to $30$ per cent between $\omega=0.05$ and $0.2$, where the Bose factor is large, and its power is $15$ per cent above the Teukolsky value at $a_*=0$. This is the source of the scalar differences at low spin.

The superradiant range matters at high spin. The share of the Teukolsky power that comes from $\omega<m\Omega_H$ is $0.1$ per cent at $a_*=0.3$, $3.8$ per cent at $0.6$, $32.6$ per cent at $0.9$ and $76.1$ per cent at $0.99$ for the photon. For the scalar field, with $l=0$ included, the shares are below $0.1$, $1.0$, $24.4$ and $74.1$ per cent. A model without the lobe therefore gives only $25.0$ per cent (photon) and $26.2$ per cent (scalar) of the power at $a_*=0.99$, and the number rate is affected in the same way. All shares and ratios refer to $l\le3$. With the lobe, the model reproduces the Teukolsky power to within $4.6$ per cent and the number rate to within $5.1$ per cent for the photon at all five spins. For the scalar field, at $a_*=0.9$ and $0.99$ the power is within $1.4$ per cent and the number rate within $3.0$ per cent of the Teukolsky values.

At $a_*=0.99$ the multipoles $l=1$, $2$ and $3$ of the photon, each summed over $m$, carry $48.7$, $33.8$ and $17.5$ per cent of the Teukolsky power for $l\le3$. The modes with $l=m$ give almost all of this power, and the modes with $l\ne m$ carry less than $0.01$ per cent. The ratios of the model to the Teukolsky power for the modes $l=m=1$, $2$ and $3$ are $1.032$, $0.997$ and $0.981$. For the scalar field the multipoles $l=1$, $2$ and $3$ carry $28.5$, $41.5$ and $29.9$ per cent, the mode $l=0$ carries $0.07$ per cent, and the ratios for the modes $l=m=1$, $2$ and $3$ are $1.054$, $0.991$ and $0.993$.

The scalar power computed from the Teukolsky data for $0.02\le\omega\le2.4$ agrees with the values of Taylor, Chambers and Hiscock \cite{taylor1998} for $M^2\,dM/dt$. At $a_*=0$ it is $7.42\times10^{-5}$ against $7.44\times10^{-5}$, and at $a_*=0.9$, with $l\le4$, it is $1.027\times10^{-4}$ against $1.024\times10^{-4}$. At $a_*=0.99$ the sums over $l\le4$ and $l\le6$ are $2.03\times10^{-4}$ and $2.253\times10^{-4}$ against $2.283\times10^{-4}$, where the integral for $l\ge4$ is taken up to $\omega=3.0$. The remaining difference of $1.3$ per cent is consistent with the modes $l\ge7$, which are not included (Section~\ref{sec:discussion}).

\section{Discussion}
\label{sec:discussion}

The model combines a known low-frequency result, quasinormal modes and a short fitted expression for the superradiant range. This section states where the model has limits.

The model is tested for the scalar field and the photon on Kerr black holes, for $l\le3$ and for the spins in the data set, up to $a_*=0.99$. Other fields, higher multipoles and other spins are not tested. The Teukolsky data have a numerical error below $2\times10^{-5}$ (Section~\ref{sec:solver}), which is much smaller than the model errors discussed here.

The model is not a closed expression in $a_*$ and $l$. The low-frequency part, Eq.~(\ref{eq:page}), is explicit, but the matching in Eq.~(\ref{eq:conditions}) needs the fundamental mode and the first overtone of each $(s,l,m)$ at each spin. These frequencies are computed numerically with the method of Leaver.

For $\omega>m\Omega_H$ the model gives $\Gamma$ at any spin once the fundamental mode and the first overtone of the mode are known. For $\omega<m\Omega_H$ the lobe exists only at the four spins of Table~\ref{tab:lobe} and only for the modes with $l=m\le3$, so the full model is available at these spins only. For $\omega>m\Omega_H$ it has no fitted coefficient and it has the correct low-frequency behaviour. It vanishes at $\omega=m\Omega_H$ in proportion to $k$, so that the emission rate is finite. Public codes give $\Gamma$ as tables on a grid of spins and energies \cite{arbey2019blackhawk,arbey2021blackhawk2,arbey2026blackhawk3}.

For $\omega>m\Omega_H$ the absolute error of the model in $\Gamma$ is of the same size as that of Eq.~(\ref{eq:K}) alone. The gain of the model is not a smaller error in $\Gamma$. Its gain is the correct behaviour at low frequency and close to $\omega=m\Omega_H$, which is what the emission rate needs.

The superradiant lobe is described by fitted coefficients. They are tabulated at four spins and are not interpolated in $a_*$. Only the modes with $l=m$ are fitted, and the modes with $l\ne m$ are set to zero. The fit error is up to $7$ per cent of the depth of the lobe. The lobe is small in absolute terms: for the photon with $l=m=1$ the largest $|\Gamma|$ in the lobe is $0.041$ at $a_*=0.99$ (Table~\ref{tab:amp}). Its effect on the emission is large only because the Bose factor is large in this range. The emission rate of the model is finite at $\omega=m\Omega_H$ but has a step there, of up to $22$ per cent for the modes with $l=m$, because the two parts of the model are not matched at this frequency (Appendix~\ref{app:deriv}). At $a_*=0.99$, the model power inside the omitted windows differs from the Teukolsky power by $0.5$ per cent of the total for the photon and $0.1$ per cent for the scalar field, so the step changes these totals by less than $1$ per cent.

The lobe was also tested without fitted coefficients, by using $\Gamma=G/(1+G)$ with $G=\Gamma_{\rm P}\exp(c_1\omega+c_2\omega^2)$ for $\omega<m\Omega_H$. For the modes with $l=m$ the median error is $10.3$ per cent of the depth for the photon and $8.4$ per cent for the scalar field, against $3.8$ and $2.7$ per cent for the fitted lobe, and the largest errors are $49.5$ and $60.9$ per cent, both at $a_*=0.99$. The power at $a_*=0.99$ is then $0.77$ (photon) and $0.63$ (scalar) of the Teukolsky value. The fitted lobe is therefore kept.

The lobe fit was also tested on points that are not used in the fit. For each of the $18$ modes of Table~\ref{tab:lobe}, about $60$ further Teukolsky values were computed in the interval $0.04\,m\Omega_H<\omega<m\Omega_H$. The largest error is $7.2$ per cent of the depth for the photon and $7.0$ per cent for the scalar field, with medians of $3.6$ and $2.7$ per cent, so the errors of Section~\ref{sec:results} do not depend on the points used in the fit. The number of Teukolsky points in the lobe is between $14$ and $53$ per mode. The depth in Table~\ref{tab:lobe} is the largest $|\Gamma|$ on the data grid, and on the denser grid it is larger by at most $5.9$ per cent.

The step of the emission rate at $\omega=m\Omega_H$ was tested by fitting the lobe under the condition $b_2+b_4+b_6=c_1m\Omega_H+c_2(m\Omega_H)^2$, which gives $F_L=F_R$ and a continuous rate. The largest lobe error then rises to $9.2$ per cent (photon) and $11.1$ per cent (scalar field), with medians of $5.3$ and $5.9$ per cent. The power ratios of Table~\ref{tab:power} change by at most $1.1$ per cent, and the highest point of the photon spectrum stays $12$ and $17$ per cent above the Teukolsky value at $a_*=0.9$ and $0.99$. The step is therefore not the source of these excesses, and the fit without the condition is kept.

For $\omega>\omega_h$ the model was also tested with $\Gamma=1/(1+e^{2\pi i\mathcal{K}})$ for every mode. The median error for $l=1$ then rises from $0.0088$ to $0.0119$ for the photon and from $0.0056$ to $0.0066$ for the scalar field, and the largest errors stay at $0.030$ and $0.029$. The medians over $l=1$ to $3$ are $0.0013$ in both cases for the photon and change from $0.0013$ to $0.0011$ for the scalar field. The model of Eq.~(\ref{eq:model}) is kept because it is closer to the data for $l=1$.

The emission totals are computed for $0.02\le\omega\le2.4$ and $l\le3$. Emission outside this range is not included, for the model and for the Teukolsky data alike. Lowering the upper limit from $2.4$ to $2.0$ leaves the ratio of the model to the Teukolsky power at $a_*=0.99$ unchanged, at $1.011$ for the photon and $1.010$ for the scalar field. Modes with $l\ge4$ are not included in the totals. The Teukolsky power of $l=4$ adds $0.09$, $1.9$ and $8.1$ per cent to the $l\le3$ total for the photon, and $0.06$, $3.5$ and $17.3$ per cent for the scalar field, at $a_*=0.6$, $0.9$ and $0.99$, and less than $0.01$ per cent at $a_*=0$ and $0.3$. For the modes $l=m=4$ the lobe is fitted in the same way as for $l\le3$. These modes are not listed in Table~\ref{tab:lobe}, and their coefficients are given with the data. The error of the fit is $9.0$ and $2.1$ per cent of the depth for the photon and $8.5$ and $1.6$ per cent for the scalar field, at $a_*=0.9$ and $0.99$. At $a_*=0.3$ and $0.6$ the lobe of $l=m=4$ is set to zero, because its depth is below $10^{-6}$ or it has fewer than eight data points. With $l=4$ included, the superradiant range carries $75.6$ per cent of the photon power and $73.3$ per cent of the scalar power at $a_*=0.99$, and the model is within $0.8$ per cent of the Teukolsky power at this spin. At $a_*=0.99$ the modes $l=5$ and $6$ add a further $3.3$ and $1.3$ per cent of the Teukolsky power of $l\le4$ and $l\le5$ for the photon, and $7.6$ and $3.1$ per cent for the scalar field, so the power with $l\le6$ is $13.1$ per cent (photon) and $30.1$ per cent (scalar) above the value for $l\le3$. For the mode $l=m=6$ the limit $6\Omega_H=2.60$ lies above $\omega=2.4$, and about three quarters of its power is emitted above $\omega=2.4$, so the integral for $l\ge4$ is taken up to $\omega=3.0$. The modes $l\ge7$ are not computed. The model is above the Teukolsky power by $1.1$ to $4.6$ per cent for the photon and by $1.0$ to $13.8$ per cent for the scalar field in Table~\ref{tab:power}, and this difference is not reduced by the lobe. The largest scalar differences occur at $a_*\le0.6$ and come from $l=0$. For the scalar mode $l=0$ at low spin the model is not recommended, because its power is $15$ per cent above the Teukolsky value at $a_*=0$ (Section~\ref{sec:results}). Neutrinos and gravitons are not included.

\section{Conclusions}
\label{sec:conclusions}

This paper gives a physics-informed model of the grey-body factor of Kerr black holes for the scalar field and the photon. For $\omega>m\Omega_H$ it joins the low-frequency result of Page with the quasinormal modes, through two constants fixed by the modes themselves. No Teukolsky data are used in this part. For $\omega<m\Omega_H$ the superradiant lobe is described by a three-coefficient expression fitted to the data.

The quasinormal-mode formula alone has a median absolute error of $0.0010$ for the scalar field and $0.0011$ for the photon, with largest errors of $0.029$ and $0.046$. It does not vanish at low frequency and it cannot give negative values of $\Gamma$. The model has median errors of $0.0013$ for both fields and largest errors of $0.029$ and $0.030$ for $\omega>m\Omega_H$, and it has the correct low-frequency behaviour. The lobe fit reproduces the superradiant range to within $7.2$ per cent of its depth for the photon and $7.1$ per cent for the scalar field. In the photon emission spectrum summed over $l\le3$, the highest point of the model is above the Teukolsky value by $12$ per cent at $a_*=0.9$ and by $17$ per cent at $a_*=0.99$.

The model gives finite Hawking emission rates. For $l\le3$ and spins up to $a_*=0.99$, the power agrees with the Teukolsky values to within $4.6$ per cent for the photon. For the scalar field the difference is up to $13.8$ per cent at $a_*\le0.6$, where the mode $l=0$ carries most of the power, and $1.4$ per cent or less at $a_*=0.9$ and $0.99$. The superradiant range carries $76$ per cent of the photon power and $74$ per cent of the scalar power at $a_*=0.99$ for $l\le3$, so it cannot be left out at high spin. At $a_*=0.99$ the modes $l=4$ to $6$ add $13.1$ per cent (photon) and $30.1$ per cent (scalar) to the Teukolsky power of $l\le3$, and the contribution of each mode falls with $l$, so the totals for $l\le3$ are not the full emission at this spin.

\section*{Acknowledgments}
The present research work was funded by Princess Nourah bint Abdulrahman University Researchers Supporting
Project number (PNURSP2026R59), Princess Nourah bint Abdulrahman University, Riyadh, Saudi Arabia. 

\section*{Competing interests}

The authors declare that they have no known competing financial interests or personal relationships that could have appeared to influence the work reported in this paper.

\section*{Use of AI}
The authors used an AI assistant (Claude, Anthropic) to enhance the linguistic clarity and grammar of the manuscript. All calculations were performed by the authors on Google Colab. The authors reviewed and verified all AI-assisted output and take full responsibility for the content of the publication.

\section*{Data availability}

The Teukolsky grey-body factor data for the scalar field and the photon, the tracked quasinormal frequencies, the coefficients of the superradiant lobe and the Python code that produces the tables and figures are available at \href{https://drive.google.com/drive/folders/1HpdQA6Rrd0UB60Z-Hbh_MyuXTkfh41CH}{Google Drive}.

\bibliographystyle{unsrt}
\bibliography{references}

\appendix

\section{Derivations}
\label{app:deriv}

This appendix gives the steps behind three statements of Section~\ref{sec:model}: the choice of the matching conditions, the solution for $c_1$ and $c_2$, and the finite emission rate at $\omega=m\Omega_H$.

\subsection{Matching conditions}

With the logistic function $\sigma(y)=1/(1+e^{-y})$, the quasinormal-mode formula is
\begin{equation}
\Gamma_{\rm K}(\omega)=\frac{1}{1+e^{2\pi i\mathcal{K}}}=\sigma\!\left(-2\pi\,i\mathcal{K}\right).
\label{eq:logistic}
\end{equation}
The model, Eq.~(\ref{eq:model}), has the same form, $\Gamma=\sigma(y)$, with $y=\ln\Gamma_{\rm P}+c_1\omega+c_2\omega^2$ in place of $-2\pi\,i\mathcal{K}$. Two functions of the form $\sigma(y)$ have the same value and the same slope at a point when $y$ and $dy/d\omega$ agree there, because $d\sigma/d\omega=\sigma(1-\sigma)\,dy/d\omega$. At $\omega_h$ the quantity $i\mathcal{K}$ is zero, so Eq.~(\ref{eq:logistic}) gives $\Gamma_{\rm K}=1/2$. Equal value and slope therefore require $y(\omega_h)=0$ and $dy/d\omega=-2\pi\,d(i\mathcal{K})/d\omega$ at $\omega_h$. These are the two conditions in Eq.~(\ref{eq:conditions}).

\subsection{Solution for the two constants}

Let $L(\omega)=\ln\Gamma_{\rm P}(\omega)$ and $S=-2\pi\,d(i\mathcal{K})/d\omega$ at $\omega_h$. Eq.~(\ref{eq:conditions}) reads
\begin{align}
L+c_1\omega_h+c_2\omega_h^2&=0,\nonumber\\
L'+c_1+2c_2\omega_h&=S,
\end{align}
with $L$ and $L'$ taken at $\omega_h$. Solving the second equation for $c_1$ and putting the result into the first equation gives
\begin{equation}
c_2=\frac{L+\omega_h\,(S-L')}{\omega_h^2},\qquad
c_1=L'-S-\frac{2L}{\omega_h}.
\label{eq:csol}
\end{equation}
Both follow from the horizon parameters and the two quasinormal frequencies. For $k>0$, Eq.~(\ref{eq:page}) gives $L=\text{const}+\ln k+(2l+1)\ln\omega+\sum_{n=1}^{l}\ln\!\left(1+k^2/n^2\kappa^2\right)$, and with $dk/d\omega=1$ its slope is
\begin{equation}
L'=\frac{1}{k}+\frac{2l+1}{\omega}+\sum_{n=1}^{l}\frac{2k}{n^2\kappa^2+k^2}.
\label{eq:Lp}
\end{equation}
Eq.~(\ref{eq:K}) is a polynomial in $x=\omega^2-R_0^2$,
\begin{equation}
i\mathcal{K}=a_0+a_1x+a_2x^2+a_3x^3,
\end{equation}
with
\begin{align}
a_0&=-\frac{R_0-R_1}{16I_0},\nonumber\\
a_1&=\frac{1}{4R_0I_0}\left[1+\frac{(R_0-R_1)^2}{32I_0^2}-\frac{3I_0-I_1}{24I_0}\right],\nonumber\\
a_2&=-\frac{1}{16R_0^3I_0}\left[1+\frac{R_0(R_0-R_1)}{4I_0^2}\right],\nonumber\\
a_3&=\frac{1}{32R_0^5I_0}\left[1+\frac{R_0(R_0-R_1)}{4I_0^2}+R_0^2\left(\frac{(R_0-R_1)^2}{16I_0^4}-\frac{3I_0-I_1}{12I_0}\right)\right],\nonumber
\end{align}
so that
\begin{equation}
\frac{d(i\mathcal{K})}{d\omega}=2\omega\left(a_1+2a_2x+3a_3x^2\right).
\end{equation}
Eq.~(\ref{eq:csol}) agrees with the numerical solution of the two linear equations to better than $10^{-8}$ for four test modes. Table~\ref{tab:match} lists the quasinormal frequencies and the constants for the modes with $l=m\le3$ at $a_*=0.9$ and $0.99$.

\begin{table}[!htbp]
\centering
\caption{Quasinormal frequencies and matching constants for the modes with $l=m$ at $a_*=0.9$ and $0.99$. Here $\omega_0$ and $\omega_1$ are the fundamental mode and the first overtone, and $\omega_h$ is the frequency at which $i\mathcal{K}=0$.}
\label{tab:match}
\footnotesize
\setlength{\tabcolsep}{3pt}
\begin{tabular}{lllllllll}
\toprule
Field & $l=m$ & $a_*$ & $\omega_0$ & $\omega_1$ & $\omega_h$ & $m\Omega_H$ & $c_1$ & $c_2$ \\
\midrule
Photon & 1 & 0.90 & $0.3876-0.0656\,i$ & $0.3809-0.1978\,i$ & 0.3884 & 0.3134 & $5.36$ & $20.92$ \\
Photon & 2 & 0.90 & $0.7504-0.0671\,i$ & $0.7472-0.2016\,i$ & 0.7508 & 0.6268 & $1.03$ & $14.87$ \\
Photon & 3 & 0.90 & $1.1071-0.0675\,i$ & $1.1050-0.2027\,i$ & 1.1074 & 0.9402 & $-0.01$ & $10.61$ \\
Photon & 1 & 0.99 & $0.4634-0.0313\,i$ & $0.4602-0.0914\,i$ & 0.4638 & 0.4338 & $-12.55$ & $64.79$ \\
Photon & 2 & 0.99 & $0.9100-0.0301\,i$ & $0.9094-0.0900\,i$ & 0.9101 & 0.8676 & $-24.25$ & $43.76$ \\
Photon & 3 & 0.99 & $1.3555-0.0299\,i$ & $1.3553-0.0896\,i$ & 1.3555 & 1.3014 & $-27.08$ & $30.90$ \\
\midrule
Scalar & 1 & 0.90 & $0.4372-0.0718\,i$ & $0.4270-0.2150\,i$ & 0.4385 & 0.3134 & $2.45$ & $22.76$ \\
Scalar & 2 & 0.90 & $0.7816-0.0693\,i$ & $0.7777-0.2080\,i$ & 0.7821 & 0.6268 & $0.39$ & $14.61$ \\
Scalar & 3 & 0.90 & $1.1301-0.0686\,i$ & $1.1278-0.2060\,i$ & 1.1304 & 0.9402 & $-0.30$ & $10.47$ \\
Scalar & 1 & 0.99 & $0.4934-0.0367\,i$ & $0.4837-0.0988\,i$ & 0.4947 & 0.4338 & $-12.90$ & $59.33$ \\
Scalar & 2 & 0.99 & $0.9280-0.0311\,i$ & $0.9267-0.0926\,i$ & 0.9282 & 0.8676 & $-26.13$ & $44.56$ \\
Scalar & 3 & 0.99 & $1.3686-0.0302\,i$ & $1.3683-0.0907\,i$ & 1.3687 & 1.3014 & $-28.27$ & $31.34$ \\
\bottomrule
\end{tabular}
\end{table}

\subsection{Emission rate at the superradiant limit}

Close to $\omega=m\Omega_H$ the Bose factor is $1/(e^{2\pi k/\kappa}-1)=\kappa/(2\pi k)+O(1)$. In Eq.~(\ref{eq:page}) the product over $n$ is equal to one at $k=0$, so $\Gamma_{\rm P}=Ck$ with
\begin{equation}
C=\left[\frac{(l-s)!\,(l+s)!}{(2l)!\,(2l+1)!!}\right]^{2}\frac{2}{\kappa}\left(\frac{A_H\kappa\,\omega}{2\pi}\right)^{2l+1}.
\end{equation}
The product of $\Gamma_{\rm P}$ and the Bose factor therefore tends to the finite value
\begin{align}
\lim_{k\to0}\frac{\Gamma_{\rm P}}{e^{2\pi k/\kappa}-1}&=\frac{C\kappa}{2\pi}\nonumber\\
&=\frac{1}{\pi}\left[\frac{(l-s)!\,(l+s)!}{(2l)!\,(2l+1)!!}\right]^{2}\left(\frac{A_H\kappa\,m\Omega_H}{2\pi}\right)^{2l+1},
\label{eq:limit}
\end{align}
from both sides, because $\Gamma_{\rm P}$ and the Bose factor change sign together.

The model has the limit of Eq.~(\ref{eq:limit}) multiplied by a different factor on each side. For $k>0$ the argument of $\sigma$ tends to $-\infty$, so $\Gamma\to\Gamma_{\rm P}\,F_R$ with $F_R=\exp(c_1\omega+c_2\omega^2)$ at $\omega=m\Omega_H$. For $k<0$, Eq.~(\ref{eq:lobe}) at $\xi=1$ gives $F_L=\exp(b_2+b_4+b_6)$. The rate of the model is finite on both sides, and it has a step at $\omega=m\Omega_H$ with the ratio $F_R/F_L$. This ratio lies between $0.83$ and $1.22$ for the modes with $l=m$ at $a_*=0.3$, $0.6$, $0.9$ and $0.99$, for both fields. The exact grey-body factor has no step.

\end{document}